# High-Resolution Ambiguity-Free Ranging with Electro-Optically Modulated Chaotic Kerr Microcombs

Jiarong Liu[1,2], Mingxin Du[1,2,3], Yalong Xu[1,2], Zheng Hu[1,2], Qiongfang Hu[1,2], Xiyao Song[1,2], Shangjian Zhang[4], Zhe Sun[5], Ye Zheng[5], Kanzhong Yao[5], Jun Tan[6], Chao Liu[6], Kunpeng Zhai[1,2,7], Sha Zhu[1,2,3,8], and Ning Hua Zhu[1,2,3,9]

[1] Institute of Intelligent Photonics, Nankai University, Tianjin 300071, China
[2] National Key Laboratory of Semiconductor Laser, Nankai University, Tianjin 300071, China
[3] Academy for Advanced Interdisciplinary Studies, Nankai University, Tianjin 300350, China
[4] State Key Laboratory of Electronic Thin Films and Integrated Devices, School of Optoelectronic Science and Engineering, University of Electronic Science and Technology of China, Chengdu 610054, China
[5] Institute of Artificial Intelligence (TeleAI), China Telecom, Shanghai 200232, P. R. China
[6] HeXing GuangLian Technology Co., Ltd., Wuxi 214000, China
[7] e-mail: kpzhai@nankai.edu.cn [8] e-mail: zhusha@nankai.edu.cn [9] e-mail: nhzhu@nankai.edu.cn

## Abstract

Light detection and ranging systems require fine range resolution and a large unambiguous range. In random-modulated continuous-wave ranging, periodic replay of a finite modulation sequence can produce correlation replicas, while chaos-based ranging schemes are often limited by the intrinsic bandwidth of the chaotic field. Here, we demonstrate broadband laser ranging using electro-optically modulated chaotic Kerr microcombs. Electro-optic modulation broadens the probe bandwidth, while the evolving chaotic carrier reduces correlation between adjacent waveform periods and suppresses periodic replica peaks. A representative comb line achieves a range resolution of 7.89 mm, and all 24 comb lines achieve sub-centimeter resolution. Free-space measurements yield a ranging precision of 10.8 µm with a 1 µs correlation window. Dual-target measurements show approximately 12 dB replica suppression, allowing the true target peaks to be distinguished from periodic replicas across adjacent waveform periods. This architecture combines high range resolution with suppression of periodic correlation replicas and offers potential for future multiwavelength parallel ranging.

## 1. INTRODUCTION

Laser ranging is a fundamental technique for acquiring three-dimensional depth information in light detection and ranging (LiDAR) systems [1–5]. In continuous-wave (CW) ranging systems, random-modulated continuous-wave (RMCW) LiDAR generates probe waveforms through random amplitude or phase modulation and estimates the propagation delay from the cross-correlation peak between the echo and reference signals [6–7]. Compared with frequency-modulated continuous-wave (FMCW) LiDAR, RMCW does not require a wide and highly linear laser frequency sweep [8–12]. Dynamically evolving optical waveforms have also been explored for multiplexed LiDAR [13].

The ranging performance of RMCW systems is jointly governed by the detection bandwidth and the waveform repetition period. The effective bandwidth of the probe waveform determines the width of the main cross-correlation peak and therefore limits the range resolution [14–15]. For periodically repeated probe waveforms, the repetition period sets the interval between correlation replicas and limits the conventional unambiguous range [16–17]. Conventional RMCW systems typically modulate a single-frequency coherent carrier with electronically generated pseudorandom sequences [18]. Replaying a finite sequence reproduces the optical probe waveform at fixed intervals, giving rise to periodic replica peaks in the correlation response. Increasing the modulation bandwidth narrows the main peak but does not eliminate these replicas. Achieving high resolution while reducing periodic ambiguity therefore requires both sufficient probe bandwidth and lower correlation between adjacent waveform periods [14].

In recent years, on-chip chaotic Kerr microcombs have emerged as an integrated source platform for ranging with random waveforms because of their broad optical spectra, nonperiodic temporal evolution [19–22], and parallel operation across multiple wavelengths [23]. As the chaotic field continues to evolve, optical waveforms from different periods become less correlated [7, 15]. Existing chaotic microcomb ranging schemes mainly rely on the intrinsic chaos of the comb lines, leaving the range resolution constrained by the intrinsic chaotic bandwidth [7].

Silicon nitride ($Si_3N_4$) has become a widely used platform for integrated microcombs [24]. However, its Kerr nonlinearity is lower than that of highly nonlinear platforms such as aluminum gallium arsenide-on-insulator [25]. Generating a broad intrinsic chaotic bandwidth can therefore be more demanding under limited pump power [21, 23]. External modulation can provide the bandwidth required for high-resolution ranging without relying on equally broad intrinsic chaotic fluctuations from the comb lines.

To address these limitations, we propose and experimentally demonstrate a laser ranging architecture based on an electro-optically modulated chaotic Kerr microcomb. Broadband external electro-optic (EO) modulation expands the effective bandwidth of the probe waveform to provide high range resolution, while the evolving chaotic carrier reduces the correlation between adjacent waveform periods and suppresses periodic replica peaks. Experiments demonstrate sub-centimeter range resolution across all 24 comb lines. Free-space measurements show delay changes consistent with successive 1 mm target displacements and yield a ranging precision of 10.8 µm with a 1 µs correlation window. Dual-target measurements further demonstrate replica suppression, allowing the true target peaks to be distinguished from periodic replicas across adjacent waveform periods. This approach reduces the reliance on intrinsic chaotic bandwidth for high-resolution ranging while retaining the potential for multiwavelength operation.

## 2. ELECTRO-OPTICALLY MODULATED CHAOTIC KERR MICROCOMB RANGING

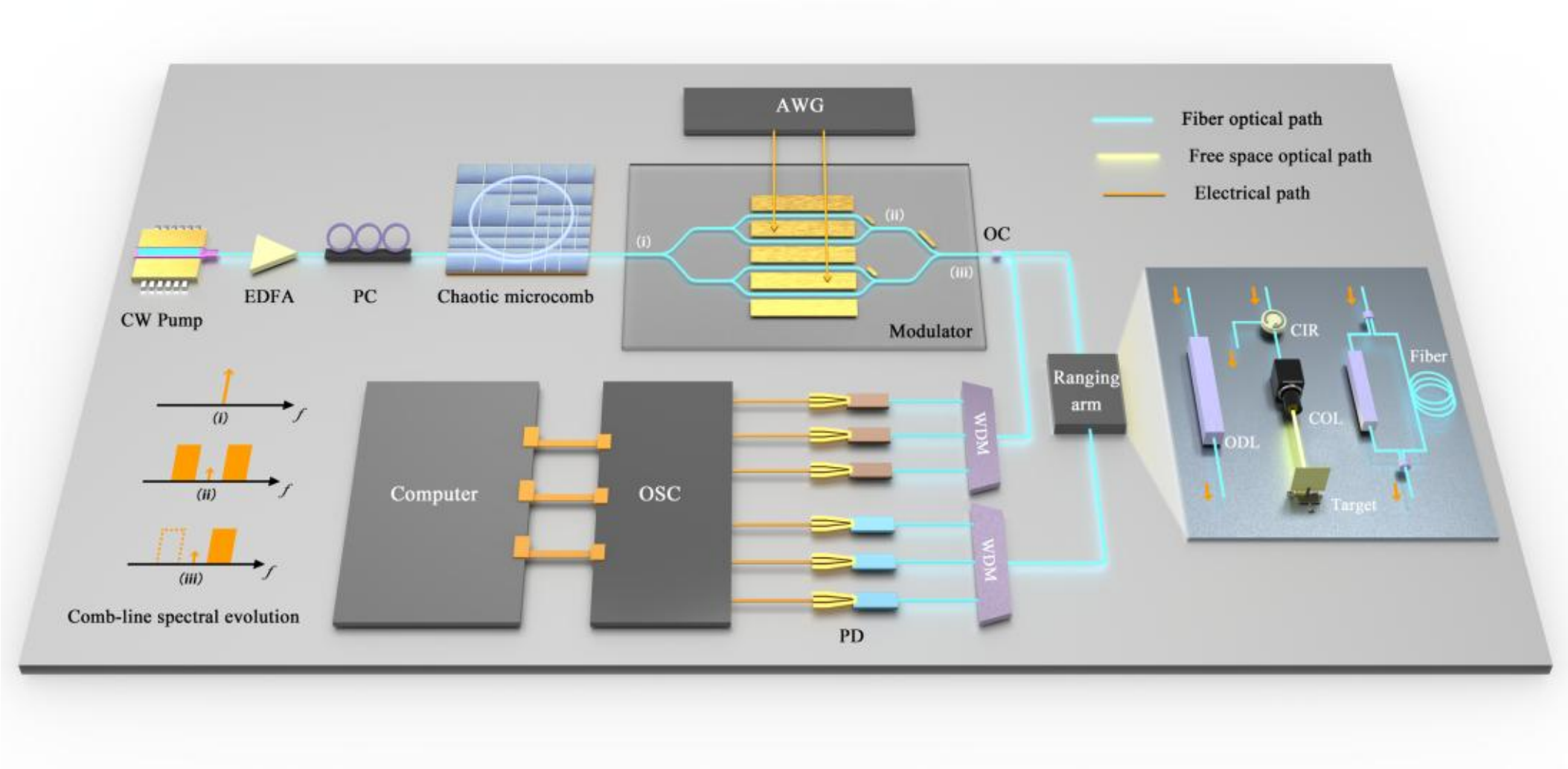

Fig. 1. Experimental setup for broadband laser ranging based on an electro-optically modulated chaotic Kerr microcomb. The inset at the lower left shows the spectral evolution of a representative comb line at positions i–iii, corresponding to the unmodulated optical carrier, carrier-suppressed double-sideband output, and carrier-suppressed single-sideband output, respectively. CW pump, continuous-wave pump; EDFA, erbium-doped fiber amplifier; PC, polarization controller; AWG, arbitrary waveform generator; OC, optical coupler; WDM, wavelength-division multiplexer; PD, photodetector; OSC, oscilloscope; CIR, optical circulator; COL, collimator; ODL, tunable optical delay line.

Fig. 1 shows the broadband laser ranging system based on an electro-optically modulated chaotic Kerr microcomb. A CW pump is amplified to approximately 33 dBm by a polarization-maintaining erbium-doped fiber amplifier (EDFA). Its polarization is then adjusted to excite the transverse-electric (TE) mode before the light is coupled into a high-$Q$ silicon nitride microring resonator through a lensed fiber with a mode-field diameter of approximately 4 µm. The free spectral range of the microring is 99.99 GHz. A chaotic Kerr microcomb is generated by adjusting the detuning between the pump and the cavity mode.

After suppression of the residual pump, the entire chaotic microcomb spectrum is sent to an in-phase/quadrature (I/Q) modulator driven by broadband random radio-frequency (RF) waveforms generated by an arbitrary waveform generator (AWG). This produces broadband carrier-suppressed single-sideband (CS-SSB) modulation on each comb line. The inset in the lower left of Fig. 1 illustrates the spectral evolution of a representative comb line at positions i–iii. Position i corresponds to the unmodulated optical carrier. In the two modulation arms, the carrier is suppressed while broadband modulation sidebands are generated on both sides, resulting in the carrier-suppressed double-sideband spectrum shown at position ii. After phase control and coherent combination of the two quadrature modulation signals, one sideband is suppressed, producing the broadband CS-SSB output at position iii. Because the modulation acts on the entire microcomb spectrum, different comb lines can share the same broadband modulation front end, enabling subsequent wavelength selection and ranging characterization across multiple comb lines.

The modulated microcomb is divided by an optical coupler into a ranging arm and a local reference arm. Light in the ranging arm propagates along the target path and returns as the echo, while the local reference is sent directly to the receiver. The same comb line is selected from each optical signal by optical filtering. The two selected signals are then detected by separate 30 GHz photodetectors (PDs) and synchronously acquired by an oscilloscope. The propagation delay is determined from the cross-correlation peak between the echo and reference signals and is subsequently converted into distance. Three target configurations are used in the experiments: a tunable optical delay line (ODL), a free-space reflection path, and a dual-target path consisting of a 500 m fiber delay branch and an ODL. These configurations are used to evaluate the delay measurement performance, verify free-space displacement ranging, and assess dual-target ranging and periodic replica suppression across adjacent waveform periods, respectively.

## 3. BROADBAND MODULATION AND CORRELATION RESPONSE

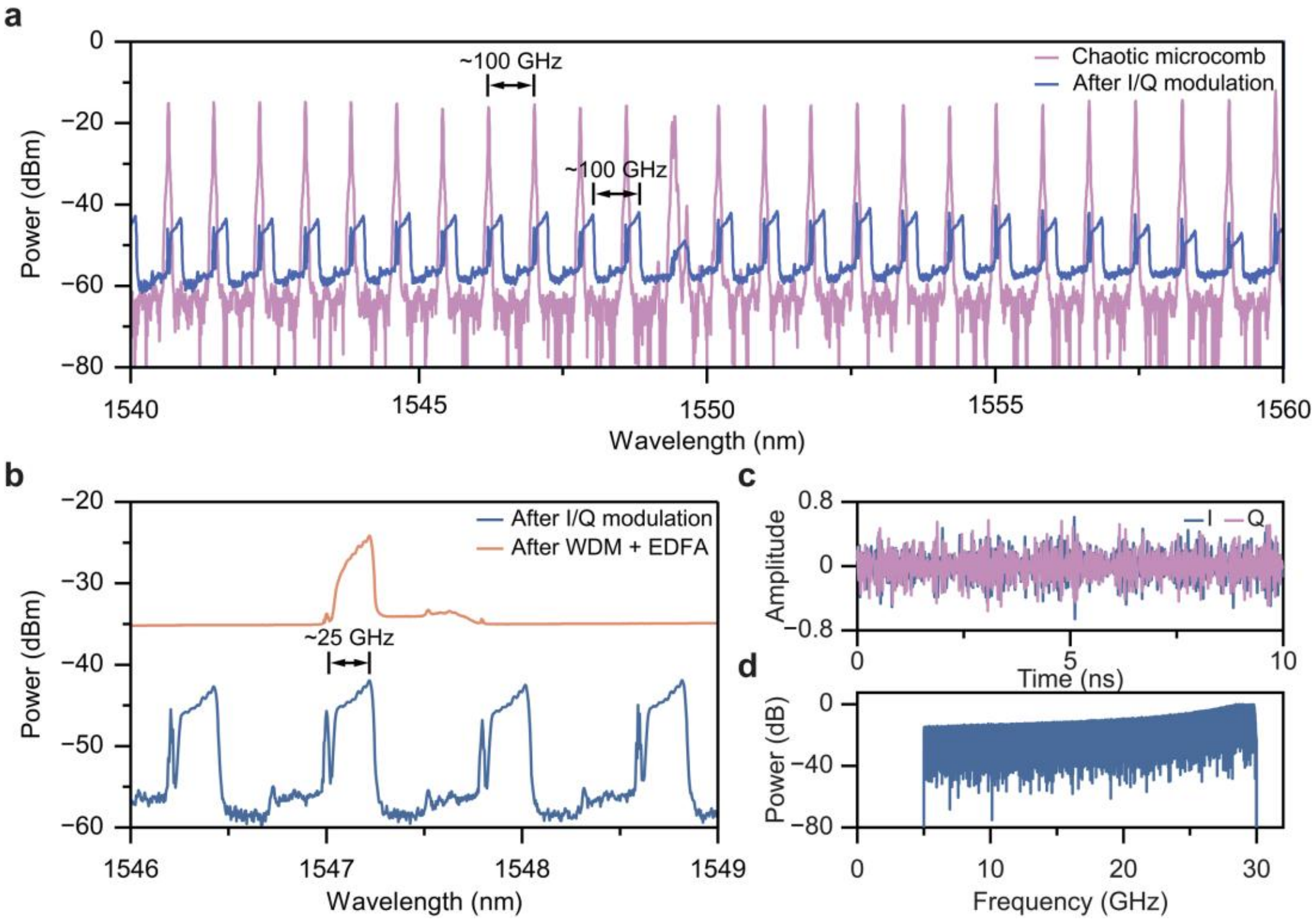

Fig. 2. Broadband electro-optic (EO) modulation of a chaotic Kerr microcomb. (a) Optical spectra of the chaotic Kerr microcomb before and after broadband in-phase/quadrature (I/Q) modulation. (b) Optical spectra of a representative comb line after I/Q modulation and after WDM selection and EDFA amplification. (c) Random I/Q drive waveforms loaded into the AWG. (d) Calculated spectrum of the random drive waveforms.

The broadband random drive waveforms are first synthesized in the frequency domain, loaded into the 64 GSa/s AWG, and output through synchronized I/Q channels for EO modulation. The two Mach–Zehnder submodulators in the I/Q modulator are biased at their minimum transmission points, while the main modulator is operated at the quadrature point to realize broadband CS-SSB modulation. Fig. 2(a) compares the microcomb spectra before and after broadband I/Q modulation. The modulation produces a broadband sideband on the same side of each comb line, as illustrated by the enlarged spectrum in Fig. 2(b).

After wavelength-division multiplexer (WDM) selection and EDFA amplification, the measured single-sided modulation bandwidth is approximately 25 GHz. Fig. 2(c) and (d) show the random I/Q drive waveforms and their calculated spectrum, respectively. The drive spectrum spans 5–30 GHz, corresponding to a bandwidth of approximately 25 GHz, consistent with the measured single-sided modulation bandwidth of the representative comb line.

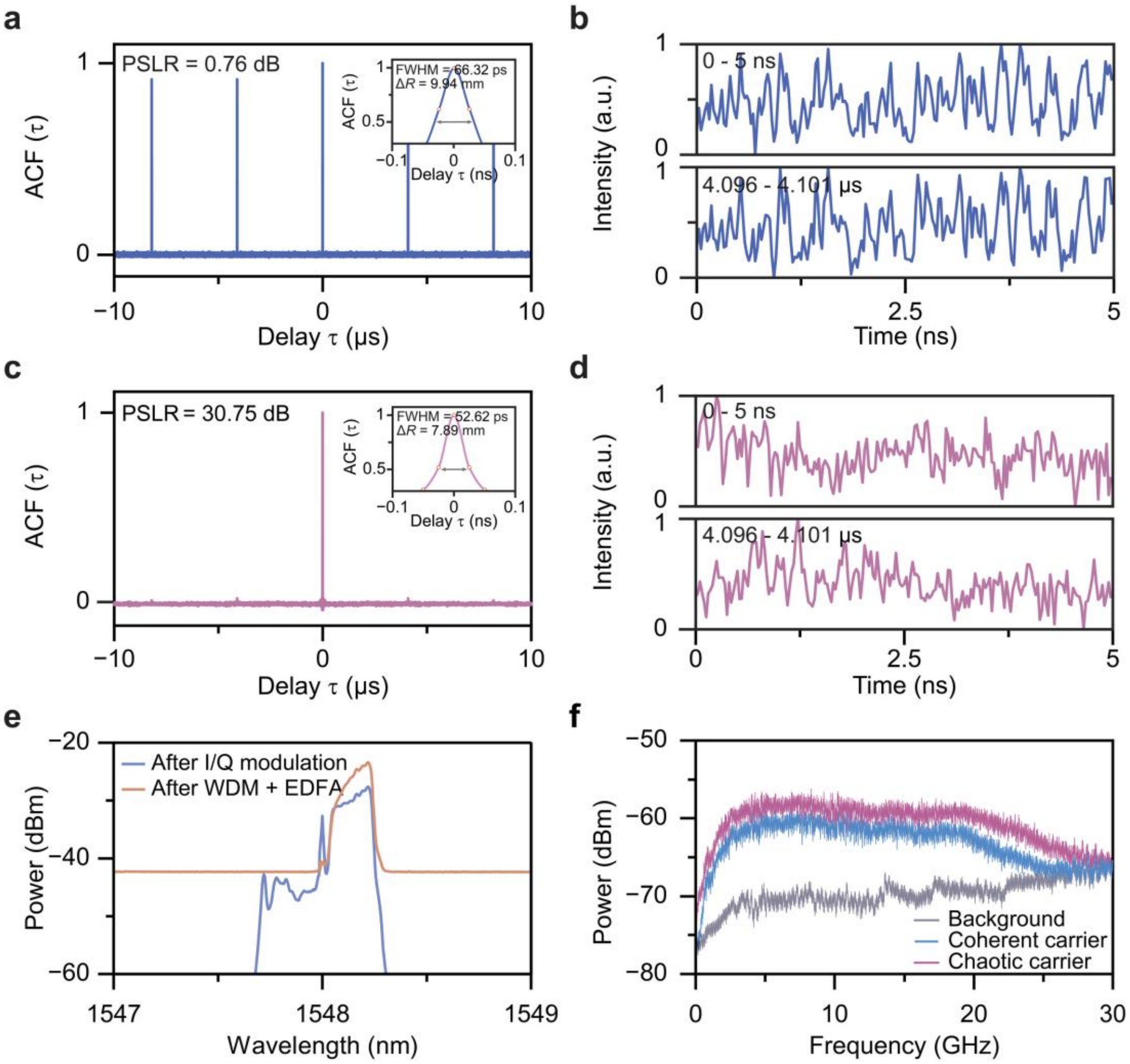

Fig. 3. Correlation responses of coherent and chaotic carriers under identical broadband modulation. (a) Normalized autocorrelation function (ACF) of the single-frequency coherent carrier; the inset shows the main ACF peak. (b) Two representative 5 ns waveform segments of the coherent carrier separated by one waveform repetition period. (c) Normalized ACF of the chaotic comb-line carrier; the inset shows the main ACF peak. (d) Corresponding waveform segments of the chaotic comb-line carrier. (e) Optical spectra of the single-frequency coherent carrier after in-phase/quadrature (I/Q) modulation and after wavelength-division multiplexer (WDM) selection and erbium-doped fiber amplifier (EDFA) amplification. (f) Radio frequency (RF) spectra of the detection background and signals obtained with the single-frequency coherent and chaotic comb-line carriers.

To isolate the effect of the carrier state on the correlation response, we compared a single-frequency coherent carrier with a chaotic comb-line carrier under matched optical power and identical modulation, detection, and signal processing conditions. Both carriers were modulated by the same random waveform with a repetition period of 4.096 µs. The signals were synchronously acquired by the oscilloscope at 40 GSa/s, and the full 20 µs records were used for the correlation calculation.

Fig. 3(a) and (c) show the normalized autocorrelation functions (ACFs) of the single-frequency coherent carrier and the chaotic comb-line carrier over a long delay range, respectively. The periodic replica level is quantified by the peak-to-sidelobe ratio (PSLR), defined as

$$\mathrm{PSLR} = 20\log_{10}\left(\frac{A_{\mathrm{main}}}{A_{\mathrm{side}}}\right), \tag{1}$$

where $A_{\mathrm{main}}$ is the amplitude of the main peak and $A_{\mathrm{side}}$ is the amplitude of the largest sidelobe. As shown in Fig. 3(a), the single-frequency coherent carrier produces pronounced periodic replica peaks at delays corresponding to integer multiples of the waveform period. The strongest replica has a normalized amplitude of 0.916, corresponding to a PSLR of 0.76 dB. With the chaotic comb-line carrier in Fig. 3(c), the strongest replica is reduced to 0.029 and the PSLR increases to 30.75 dB, representing a 29.99 dB improvement relative to the coherent carrier. This marked reduction indicates that the continuous nonperiodic evolution of the chaotic carrier lowers the correlation between adjacent waveform periods and thereby suppresses periodic replica peaks.

Fig. 3(b) and (d) compare representative 5 ns waveform segments separated by one waveform repetition period. The coherent-carrier waveforms remain highly similar between adjacent periods, whereas the chaotic comb-line carrier exhibits distinct temporal structures as the waveform continues to evolve. This behavior is consistent with the pronounced difference in periodic replica levels observed in Fig. 3(a) and (c).

The insets of Fig. 3(a) and (c) show the ACF main peaks of the two carriers. The full width at half maximum (FWHM) values are 66.32 ps for the single-frequency coherent carrier and 52.62 ps for the chaotic comb-line carrier, corresponding to range resolutions of 9.94 mm and 7.89 mm, respectively. Both carriers therefore achieve sub-centimeter range resolution under the same broadband modulation conditions. Fig. 3(e) shows the optical spectra of the single-frequency coherent carrier after the same broadband I/Q modulation and after subsequent WDM selection and EDFA amplification. Fig. 3(f) compares the RF spectra of the detection background and the signals obtained with the two carriers. The two signals exhibit similar spectral envelopes and effective detection bandwidths, consistent with their comparable ACF main-peak widths. These results show that the sub-centimeter range resolution is primarily provided by the broadband EO modulation, while the chaotic carrier suppresses periodic replica peaks by reducing the correlation between adjacent waveform periods.

## 4. DELAY CALIBRATION AND RANGING PERFORMANCE

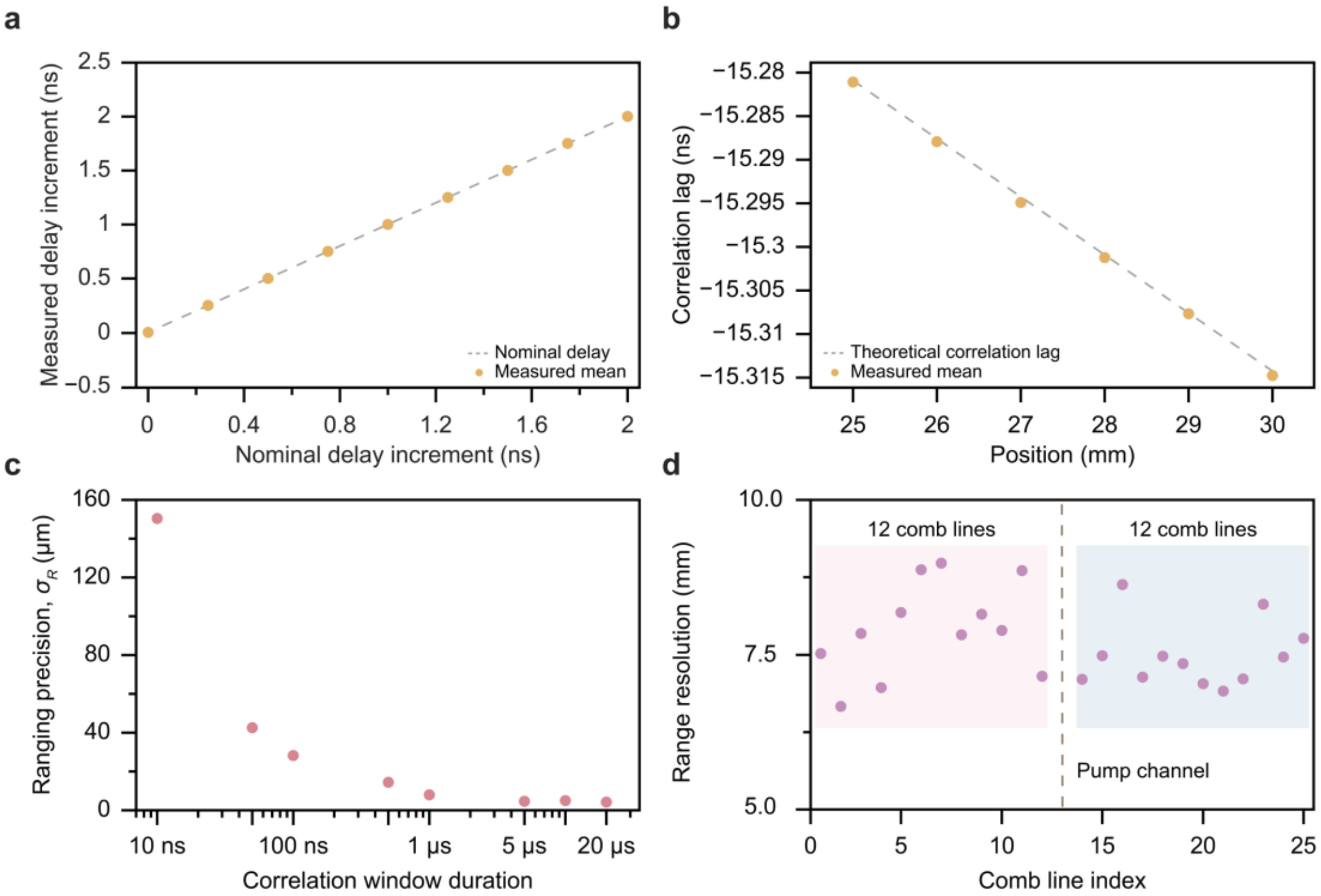

Fig. 4. Delay calibration and ranging performance. (a) Calibration of the ODL; the dashed line indicates the nominal delay. (b) Free-space displacement measurements with 1 mm steps; the vertical axis shows the signed cross-correlation lag, and the dashed line indicates its theoretical value. Markers and error bars show the mean and standard deviation; statistics are based on three repeats in (a) and six in (b). All error bars are smaller than the markers. (c) Ranging precision versus correlation window duration, quantified by the standard deviation $\sigma_R$ of repeated range estimates. (d) Range resolution of 24 chaotic comb lines; the vertical dashed line marks the pump channel.

For single-target ranging, the propagation delay is determined from the normalized cross-correlation peak between the zero-mean reference signal $x[n]$ and echo signal $y[n]$, given by

$$C_{xy}[k] = \frac{\sum_{n \in \Omega_k} x[n]y[n-k]}{\sqrt{E_x(k)E_y(k)}}, \tag{2}$$

where $\Omega_k$ denotes the set of overlapping samples at delay $k$, and $E_x(k)$ and $E_y(k)$ are the energies of the two zero-mean signals used for normalization. For the single-target measurements in this section, both energies are calculated over the full record. The propagation delay is extracted from the cross-correlation peak after subsample refinement, with implementation details provided in Appendix A.

We used the ODL to calibrate the delay measurement performance of the system. The nominal delay was varied from 0 to 2 ns in steps of 0.25 ns, with three repeated measurements at each setting. As shown in Fig. 4(a), the measured delays vary linearly with the nominal values. The mean absolute error (MAE) and root-mean-square error (RMSE) are 0.695 ps and 0.823 ps, respectively. Linear fitting gives a scale deviation of approximately 0.068%. After removing this scale deviation, the residual RMSE is 0.053 ps, while the mean standard deviation of the repeated measurements is 0.035 ps. The corresponding delay errors and residuals of the linear fit are provided in Appendix A.

We evaluated the displacement measurement capability in a free-space optical path. The target was translated from 25 to 30 mm in 1 mm steps. The displacement $\Delta L$ and the corresponding round-trip delay change satisfy

$$\Delta\tau = \frac{2\Delta L}{c}. \tag{3}$$

The signed correlation lag decreases as the target distance increases, opposite to the propagation delay increment. As shown in Fig. 4(b), the measured correlation lags agree well with the theoretical values across the sampled target positions. The MAE and RMSE are 0.193 ps and 0.243 ps, respectively. These results show that millimeter-scale target displacements can be quantified through changes in propagation delay.

Fig. 4(c) shows how ranging precision varies with correlation window duration, quantified by the standard deviation of repeated range estimates. For each window duration, one range estimate was obtained from each of five independent acquisitions, and the standard deviation was calculated. Increasing the window duration from 10 ns to 1 µs reduced the standard deviation from approximately 150 µm to 8 µm. At 5–20 µs, it decreased further to approximately 4–5 µm. After delay alignment, each acquisition contained 19 complete, nonoverlapping 1 µs correlation windows. The five independent acquisitions therefore yielded 95 range estimates with an overall standard deviation of 10.8 µm. The absolute delay errors at different positions and the distribution of the 95 range estimates are provided in Appendix A.

We characterized the range resolution of all 24 chaotic comb lines. The range resolution is defined as

$$\Delta R_{\mathrm{FWHM}} = \frac{c\Delta\tau_{\mathrm{FWHM}}}{2}. \tag{4}$$

As shown in Fig. 4(d), all 24 chaotic comb lines achieve sub-centimeter range resolution, with values of approximately 6.5–9.0 mm. The corresponding autocorrelation main peaks are provided in Appendix B. These results show that sub-centimeter range resolution can be achieved across multiple comb-line channels, supporting further extension toward multiwavelength parallel ranging.

# 5. DUAL-TARGET RANGING ACROSS WAVEFORM PERIODS

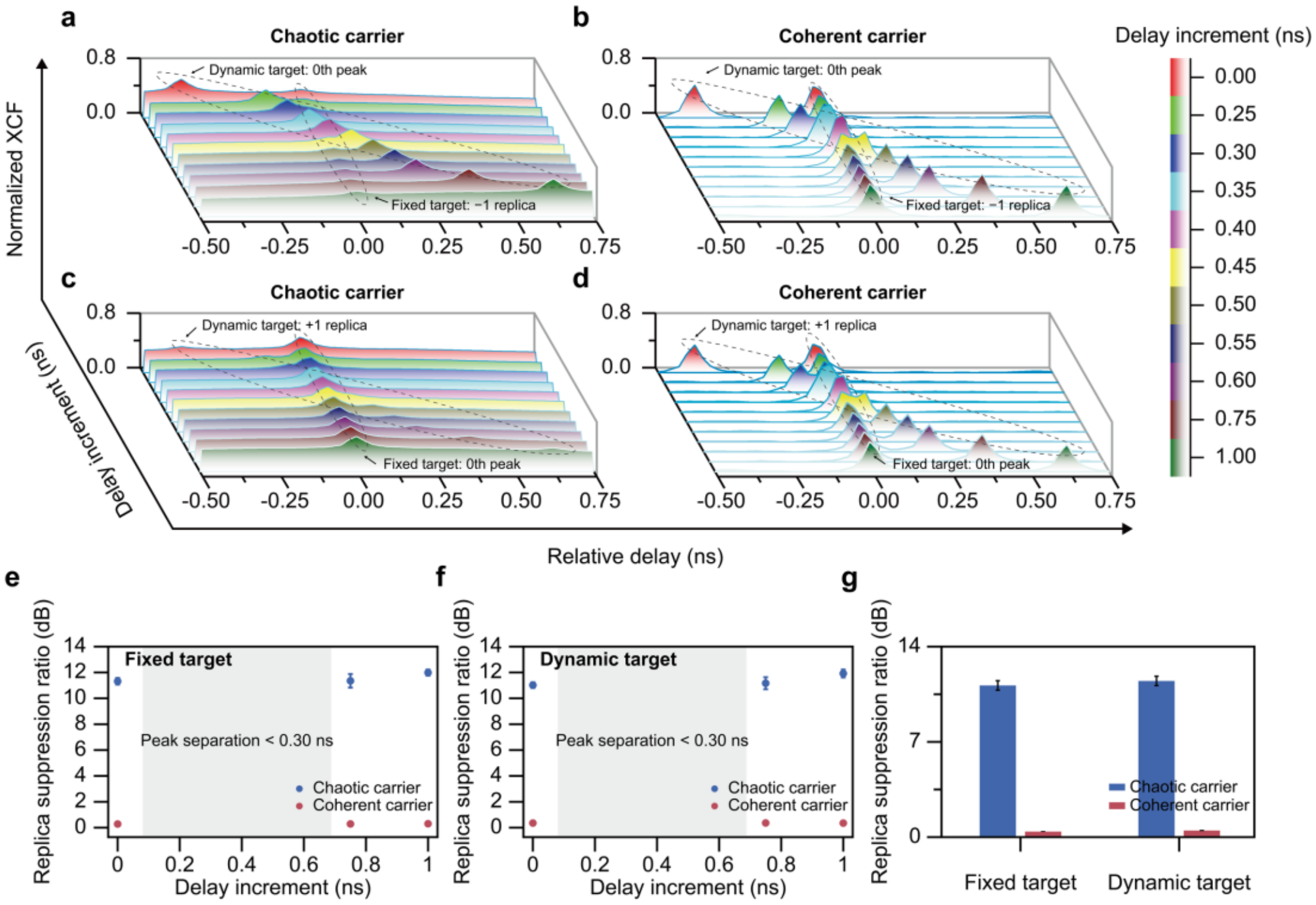

Fig. 5. Dual-target ranging across waveform periods and replica suppression. (a, c) Dual-target cross-correlation function (XCF) responses with the chaotic comb-line carrier around the zeroth-order peaks of the dynamic and fixed targets, respectively. (b, d) Corresponding results with the single-frequency coherent carrier. Colors in (a–d) indicate the nominal delay increment of the ODL. (e, f) Replica suppression ratio versus delay increment for the fixed and dynamic targets, respectively. Gray regions denote peak separations below 0.30 ns, where the zeroth-order and replica peaks overlap and are excluded from the statistics. Markers and error bars show the mean and standard deviation of six repeated measurements, respectively. (g) Replica suppression ratios for the three valid delay settings. Bars show the mean values; error bars show the pooled within-setting standard deviation.

To evaluate the ability of the chaotic carrier to suppress interference from replica peaks originating in adjacent waveform periods, two target channels were formed using a 500 m fiber delay branch and the ODL. These were defined as the fixed target and the dynamic target, respectively. The delay of the fixed target remained unchanged, whereas that of the dynamic target was adjusted using the ODL. In this experiment, the waveform repetition period was set to 2.468 µs, and the propagation delay difference between the two targets was set close to one waveform period. We refer to the genuine correlation peak at each target delay as the zeroth-order peak, and to peaks displaced by one waveform period as the $-1$ and $+1$ replicas. Because the fixed target has a larger propagation delay, its $-1$ replica falls near the zeroth-order peak of the dynamic target. The $+1$ replica of the dynamic target falls near the zeroth-order peak of the fixed target. As the ODL is adjusted, the dynamic target and its replica peaks shift together, while the fixed target remains unchanged. In Fig. 5(a) and (b), relative delay is referenced to the initial position of the dynamic target’s zeroth-order peak. In Fig. 5(c) and (d), it is referenced to the initial position of the fixed target’s zeroth-order peak.

Fig. 5(a–d) shows the correlation responses for the two carrier conditions. With the chaotic comb-line carrier, the replica peaks are strongly suppressed relative to the corresponding zeroth-order target peaks. By contrast, with the single-frequency coherent carrier, the zeroth-order target peak and the replica peak have comparable amplitudes. As the two response trajectories approach each other, peak overlap causes a pronounced shift in the estimated peak position, displacing the zeroth-order target peak from its expected location. When the separation between the two peak trajectories decreases to 31.25 ps, the peak position shift is 19.8 ps for the single-frequency coherent carrier but only 3.3 ps for the chaotic carrier. The smaller shift indicates that replica suppression reduces the influence of the replica peak on target delay estimation. This strongly overlapping case is excluded from the subsequent statistical analysis of the replica suppression ratio.

To prevent variations in the effective overlap length at different propagation delays from biasing the correlation amplitude, the dual-target analysis uses normalization over a delay-dependent overlap interval. In Eq. (2), $E_x(k)$ and $E_y(k)$ are therefore evaluated from the two zero-mean signals within the effective overlap interval at delay $k$. To quantify the suppression of replica peaks, the replica suppression ratio is defined as

$$S = 20\log_{10}\left(\frac{A_{\text{true}}}{A_{\text{replica}}}\right), \tag{5}$$

where $A_{\text{true}}$ and $A_{\text{replica}}$ denote the background-corrected peak prominences of the zeroth-order target peak and the replica peak, respectively.

When the separation between the two peaks is below 0.30 ns, the peaks overlap strongly and their individual prominences cannot be reliably separated. This region is therefore excluded from the quantitative analysis. The remaining three delay settings were each measured six times. As shown in Fig. 5(e–g), the mean replica suppression ratios for the fixed and dynamic targets with the chaotic comb-line carrier are 11.5 dB and 11.9 dB, respectively, compared with only 0.3 dB and 0.4 dB for the single-frequency coherent carrier. Together, these measurements demonstrate an inter-period replica suppression ratio of approximately 12 dB with the chaotic carrier, reducing replica interference in multi-target discrimination and delay estimation. For the analyzed peak separations, the true target peaks remain distinguishable from periodic replicas across adjacent waveform periods.

**Table 1. Performance Comparison of Representative Chaos-Based Ranging Approaches**

| Reference | Waveform source | Range resolution | Ranging precision | Replica mitigation |
| --- | --- | --- | --- | --- |
| Chen et al. [23] | Chaotic microcomb | < 3 cm | 2 mm | — |
| Lukashchuk et al. [7] | Chaotic microcomb | ≈ 10 cm | Sub-centimeter level (10 µs) | — |
| Sun et al. [15] | Multicolor pulsed chaos | ≈ 6 mm | 25.85 µm | — |
| **This work** | **Electro-optically modulated chaotic Kerr microcomb** | **7.89 mm** | **10.8 µm (1 µs)** | **≈ 12 dB replica suppression** |

*Note: For this work, 7.89 mm denotes the range resolution of a representative chaotic comb line, while 10.8 µm denotes the ranging precision obtained with a 1 µs nonoverlapping correlation window. The dash indicates that the corresponding reference did not report a metric for periodic replica suppression.*

Table 1 compares representative ranging schemes based on chaotic light. The present scheme combines broadband EO modulation with a chaotic carrier, achieving 7.89 mm range resolution together with approximately 12 dB inter-period replica suppression within the same architecture, while retaining the potential for multiwavelength scaling.

## 6. DISCUSSION AND CONCLUSION

Broadband EO modulation and the chaotic carrier address different constraints in correlation ranging. External modulation broadens the probe bandwidth, narrowing the main correlation peak and improving range resolution. The evolving chaotic carrier reduces correlation between successive waveform periods and suppresses periodic replicas. The usable bandwidth is nevertheless limited by the frequency responses of the I/Q modulator, photodetectors, and acquisition electronics, as well as modulation and filtering conditions[26]. Thin-film lithium niobate modulators with on-chip EO bandwidths exceeding 110 GHz have been demonstrated [27], but using broader modulation bandwidths for ranging would also require improvements in the detection and acquisition chain.

Ranging precision depends on the correlation window duration. Longer windows reduce the variation in repeated range estimates, as shown in Fig. 4(c). At a 1 µs window duration, 95 estimates from five independent acquisitions yielded an overall standard deviation of 10.8 µm. Shorter windows reduce the number of samples and the correlation computation per estimate, offering a trade-off between precision and potential update rate.

The shared EO modulation front end can address multiple comb lines. The present CS-SSB configuration uses one sideband per line, while improved carrier and unwanted sideband suppression could reduce the need for additional filtering. Double-sideband modulation could further improve spectral utilization if permitted by the modulation bandwidth, comb spacing, and channel filtering.

With WDM and parallel detection, the architecture could be extended to multiple ranging channels [28]. Wavelength multiplexing with microcombs has been demonstrated in free-space optical links [29], and wavelength-to-space mapping combined with beam steering could support parallel three-dimensional sensing [3]. Broadband EO modulators heterogeneously integrated on $Si_3N_4$ waveguide platforms [30–31] and soliton microcombs in X-cut thin-film lithium niobate microresonators [32] provide possible directions for further integration.

We demonstrated high-resolution correlation ranging with an EO-modulated chaotic Kerr microcomb. A representative comb line achieved 7.89 mm range resolution, and all 24 lines reached sub-centimeter resolution. Free-space measurements showed delay changes consistent with successive 1 mm target displacements and yielded 10.8 µm ranging precision with a 1 µs correlation window. Dual-target measurements yielded approximately 12 dB replica suppression, allowing true target peaks to be distinguished from periodic replicas across adjacent waveform periods at the analyzed target separations. These results establish the complementary contributions of broadband modulation to range resolution and of the evolving chaotic carrier to replica suppression.

# 7. APPENDIX

## A. DELAY CALIBRATION AND FREE-SPACE RANGING STATISTICS

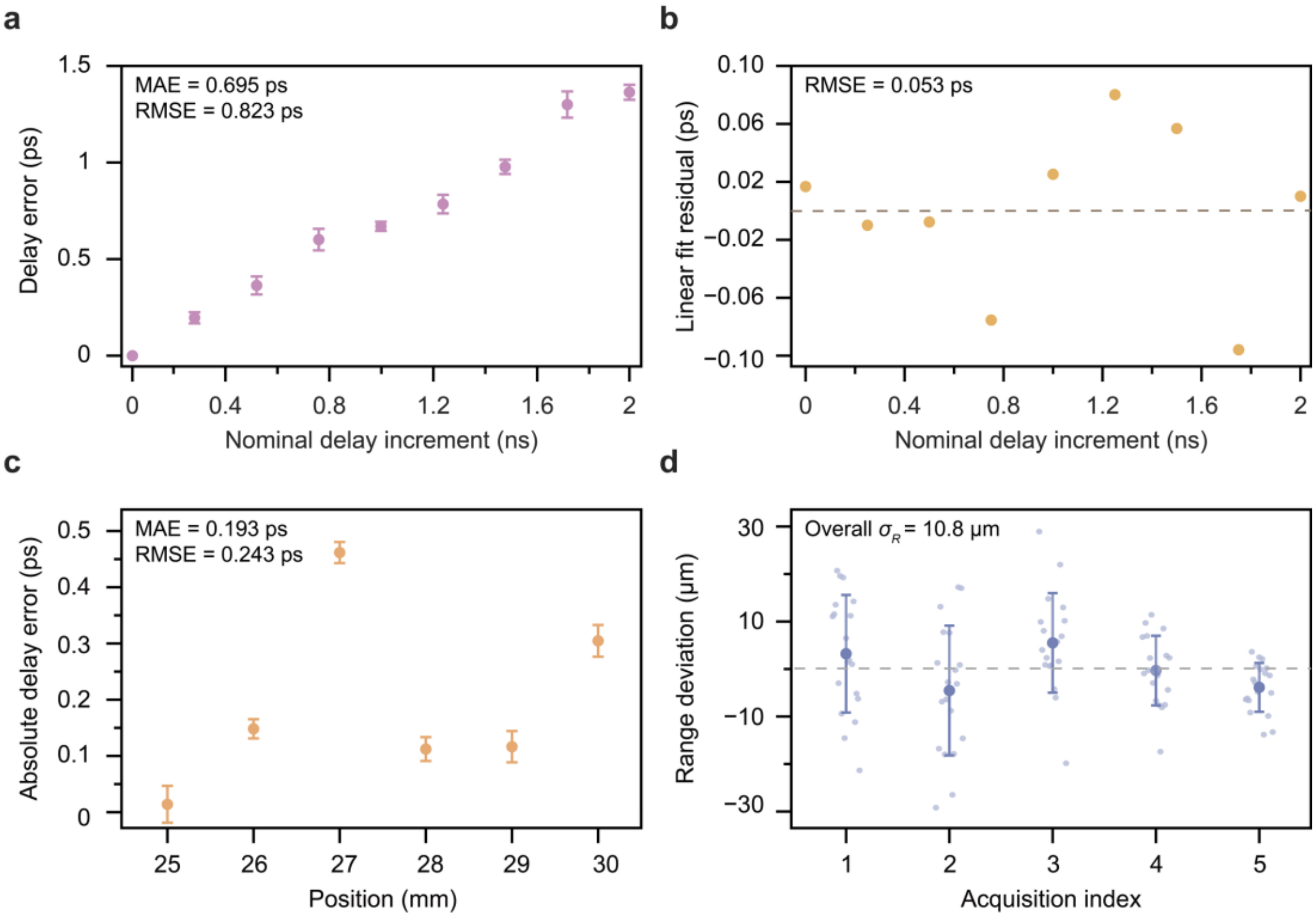

Fig. 6. Delay calibration and free-space ranging statistics. (a) Delay errors versus nominal ODL delay increment. (b) Residuals after removal of the linear scale deviation; the dashed line marks zero residual. (c) Absolute delay errors for 25–30 mm free-space displacement measurements. (d) Range deviations of 95 valid estimates from five independent acquisitions using 1 µs nonoverlapping correlation windows. Light-colored points show individual-window estimates; dark circles and error bars show the mean and standard deviation for each acquisition.

For the delay estimates reported here, the correlation-peak position was refined beyond the 25 ps sampling interval by Lanczos–sinc interpolation followed by a three-point parabolic correction. Fig. 6 provides supplementary statistics corresponding to the delay calibration and free-space ranging results in Fig. 4. Fig. 6(a) and (b) show the delay errors for different nominal ODL delay increments and the residuals after removal of the linear scale deviation, respectively. Fig. 6(c) shows the absolute delay errors for the 25–30 mm free-space displacement measurements. Fig. 6(d) presents 95 valid range estimates obtained from five independent acquisitions using 1 µs nonoverlapping correlation windows, providing the statistics used to characterize the ranging precision.

## B. ACF PEAKS OF 24 CHAOTIC COMB LINES

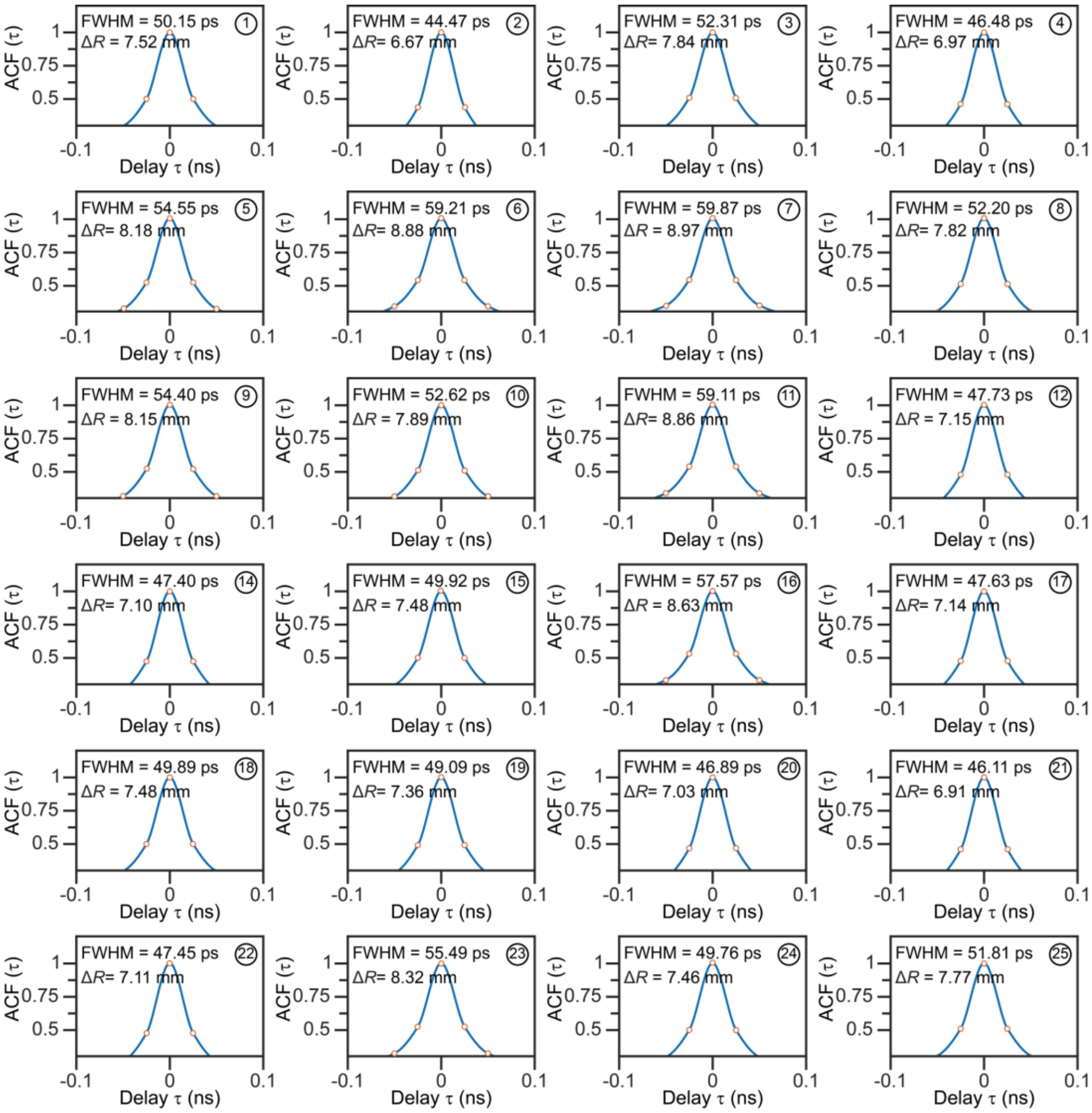

Fig. 7. Normalized ACF main peaks of 24 chaotic comb lines. The channel number in each panel corresponds to that used in Fig. 4(d).

Fig. 7 shows the normalized ACF main peaks of the 24 chaotic comb lines summarized in Fig. 4(d). The channel numbers correspond directly to those in Fig. 4(d), and each panel gives the FWHM of the ACF main peak and the corresponding range resolution.

## Funding

National Key R&D Program of China (Nos. 2024YFB2807800 and 2024YFB2807803); National Natural Science Foundation of China (No. 62305008); Fundamental Research Funds for the Central Universities (No. 063-63263242); Fundamental and Interdisciplinary Disciplines Breakthrough Plan of the Ministry of Education of China (No. JYB2025XDXM121); Fund of the State Key Laboratory of Photonics and Communications, P. R. China.

## Acknowledgment

The authors thank Prof. Junqiu Liu of the Shenzhen Institute for Quantum Science and Engineering for support with device fabrication.

## Disclosures

The authors declare no conflicts of interest.

### Data Availability

The data supporting the findings of this study are available from the corresponding author upon reasonable request.